\documentclass{article}

\usepackage[preprint]{neurips_2026}

\usepackage[utf8]{inputenc} % allow utf-8 input
\usepackage[T1]{fontenc}    % use 8-bit T1 fonts
\usepackage{hyperref}       % hyperlinks
\usepackage{url}            % simple URL typesetting
\usepackage{booktabs}       % professional-quality tables
\usepackage{amsfonts}       % blackboard math symbols
\usepackage{nicefrac}       % compact symbols for 1/2, etc.
\usepackage{microtype}      % microtypography
\usepackage{xcolor}         % colors
\usepackage{graphicx}
\usepackage{amsmath}
\usepackage{enumitem}

\title{Measure Once, Search Anywhere: Cross-GPU Energy \\ Prediction for Sustainable Model Design}

\author{%
  Zeyu Yang \quad Wes Armour \\
  Department of Engineering Science, University of Oxford \\
  \texttt{zeyu.yang@eng.ox.ac.uk} \quad \texttt{wes.armour@oerc.ox.ac.uk} \\
}

\begin{document}

\maketitle

\begin{abstract}
The energy a deployed vision model consumes is determined jointly by its architecture and by the GPU it runs on---yet designing models for a target device today requires measuring candidates on that device. We present MOSA (Measure Once, Search Anywhere), a hardware-aware model-design framework whose energy oracle is measured once, on a pool of reference GPUs, and thereafter transfers to unseen devices without any further profiling. A PCA-based anomaly router decides from hardware specifications alone whether a target GPU should be served by a gradient-boosted tree or by an ensemble of tabular transformers, keeping cross-GPU energy prediction below 10\% MAPE on devices unseen during training. Accuracy is estimated without any candidate training via a log z-score ensemble of zero-cost proxies. Together, the two surrogates allow a multi-objective evolutionary search to operate under a hard Joule budget for a GPU the practitioner does not yet own, returning Pareto-optimal ConvNets in under 30 minutes on a single workstation. Trained on ImageNet-1K under a unified recipe, the discovered models consume roughly 40\% less energy at matched accuracy---or gain 2.5\% top-1 accuracy at matched energy---relative to strong efficient baselines.
\end{abstract}

\section{Introduction}

The rapid scaling of deep learning has placed AI on an increasingly unsustainable energy trajectory. Reports from major technology providers, including Google, Meta, and Microsoft, show electricity use growing at a geometric mean rate of roughly 20--30\% year on year over the past five years, reaching tens of terawatt-hours annually by 2024~\citep{google_env_report_2025, meta_env_report_2025, microsoft_env_report_2025}. Beyond the direct costs of power and cooling, this trend increases carbon emissions and concentrates frontier AI development among a small number of organisations able to absorb these costs. Energy inefficiency also limits deployment in edge settings, where models must operate under strict battery and thermal design power constraints~\citep{yang2022instinctive, pereira2023not}.

Within this footprint, inference dominates. Between 2019 and 2021, Google reported that inference accounted for 60\% of its AI energy usage~\citep{patterson2022carbon}, while Meta observed a 70\% inference share~\citep{wu2022sustainable}. With the ubiquitous deployment of generative AI, this disparity continues to widen. Optimizing absolute energy consumption directly during the architectural design phase is therefore critical.

Hardware-Aware Neural Architecture Search (HW-NAS) automates this co-design but traditionally suffers from extreme inefficiency. Early NAS methods required thousands of GPU hours~\citep{zoph2017neural}, consuming megawatt-hours of electricity. While decoupled supernets like Once-for-All~\citep{once-for-all:} reduced search costs, adapting HW-NAS to new hardware remains a bottleneck. True energy consumption is governed by complex, hardware-specific factors like memory bandwidth and compiler optimizations (e.g., TensorRT fusion), making it far harder to optimize than theoretical FLOPs. Existing HW-NAS methods rely on exhaustive on-device profiling, static Look-Up Tables (LUTs), or few-shot meta-learning. Because all of those require target-device measurements or calibration, true zero-shot cross-hardware energy prediction remains unsolved.

A parallel bottleneck exists in evaluating model accuracy. To avoid the massive overhead of training candidates, HW-NAS often uses Zero-Cost (ZC) proxies to score untrained networks. However, individual proxies are brittle, and a search that optimizes a single proxy is free to exploit its mathematical blind spots—risking unbalanced ``glass cannon'' candidates that excel on one theoretical metric without the balanced capacity that practical accuracy requires.

We introduce Measure Once, Search Anywhere (MOSA), a framework that operates entirely zero-shot for both hardware and software. Instead of relying on relative margins, expensive training, or on-device profiling, MOSA utilizes two novel, training-free predictors. This allows practitioners to perform Absolute Hardware Bounding: restricting the search to a strict energy budget on a completely unseen GPU. Our core contributions are as follows:
\begin{itemize}[topsep=0pt,    itemsep=0pt,    parsep=2pt,    partopsep=0pt]
    \item \textbf{Zero-Shot Cross-Hardware Energy Prediction:} We propose an energy prediction pipeline requiring no target-device calibration. Using a PCA-based anomaly router to dynamically dispatch tasks to either an in-distribution symmetric tree (CatBoost) or an out-of-distribution Tabular Transformer, we achieve $<10\%$ MAPE on unseen GPUs and architectures.
    \item \textbf{Robust Log Z-Score Accuracy Proxy Aggregation:} We show that gradient-based ZC proxies collapse in heterogeneous search spaces. To guard against single-proxy exploitation, we introduce a Log Z-score aggregation that ensembles multiple ZC proxies at zero additional cost, requiring candidates to balance expressivity, spatial separability, and channel independence.
    \item \textbf{Absolute Hardware Bounding via Offline Search:} Integrating these predictors into an NSGA-II~\citep{nsga2} algorithm eliminates the massive GPU-hour footprint of traditional NAS. MOSA evaluates both accuracy and energy via tabular models and mathematical bounds, discovering optimal Pareto fronts for specific budgets entirely offline in under 30 minutes.
    \item \textbf{New Efficiency Frontier:} On ImageNet-1K, MOSA-searched models establish a new energy-accuracy Pareto frontier. Compared to efficient baselines, they use 40\% less energy at the same accuracy, or achieve a 2.5\% accuracy gain under identical energy constraints.
\end{itemize}

%%%%%%%%%%%%%%%%%%%%%%%%%%%%%%%%%%%%%%%%%%%%%%%%%%%%%%%%%%%%%%%%%%%%%%%%%%%%%%%%%%%%%%%%%%%%%%%%%%%%%%
\section{Related Work}
\paragraph{Hardware-Aware Neural Architecture Search} Hardware-Aware NAS (HW-NAS) integrates physical deployment constraints into the architectural search reward, as seen in MnasNet~\citep{mnasnet} and the decoupled supernet approach of Once-for-All~\citep{once-for-all:}. Recent frameworks like MO-HDNAS~\citep{sinha2024multi} explore multi-objective Pareto fronts across diverse edge environments. However, these methods primarily optimize for inference latency or theoretical FLOPs. While benchmarks like EC-NAS~\citep{ecnas} offer tabular datasets for energy costs, end-to-end NAS pipelines that strictly target absolute energy consumption remain underexplored. Existing methods largely rely on exhaustive on-device measurements or static Lookup Tables (LUTs). MOSA bridges this gap by elevating energy consumption to the primary search constraint, enabling absolute hardware bounding without any device-side profiling.

\paragraph{Cross-Device Performance Prediction} Surrogate hardware predictors aim to bypass the prohibitive costs of on-device benchmarking. For example, nn-Meter~\citep{nnmeter} uses random forests for kernel-level latency prediction, while BRP-NAS~\citep{brpnas} uses Graph Convolutional Networks (GCNs) to encode architectural topologies. To generalize to unseen devices, methods like HELP~\citep{HELP} and PlatformX~\citep{platformx} employ meta-learning and transferable frameworks, but still require few-shot on-device calibration. MOSA completely eliminates this calibration step, leveraging a PCA-based anomaly router to achieve accurate, strictly zero-shot cross-hardware energy prediction.

\paragraph{Zero-Cost Proxies and Proxy Ensembles}
Zero-Cost (ZC) proxies accelerate NAS by scoring untrained networks using a single minibatch. Existing proxies capture different properties: NASWOT~\citep{naswot} measures activation linear regions, Zen-NAS~\citep{zen} evaluates perturbation amplification, and NEAR~\citep{near} assesses feature rank independence. However, NAS-Bench-Suite-Zero~\citep{Nas-bench-suite-zero} shows that individual proxies are brittle and often disagree across search spaces. We also find that gradient-based proxies such as ZiCo~\citep{zico} and AZ-NAS~\citep{aznas} can collapse in heterogeneous macro-architectural spaces due to incomparable gradient magnitudes.

Recent methods combine multiple signals to mitigate individual proxy bias. UP-NAS~\citep{Up-nas} meta-learns a unified multi-proxy estimator, while EZNAS~\citep{EZNAS} uses genetic programming to evolve aggregation formulas. Unlike these computationally intensive and overfitting-prone meta-learners, MOSA introduces a training-free Log Z-score aggregation. By ensembling forward-pass proxies geometrically, we require balanced competency across complementary capacity signals at zero computational overhead—inexpensive insurance against single-proxy exploitation.

%%%%%%%%%%%%%%%%%%%%%%%%%%%%%%%%%%%%%%%%%%%%%%%%%%%%%%%%%%%%%%%%%%%%%%%%%%%%%%%%%%%%%%%%%%%%%%%%%%%%%%
\section{Empirical Motivation and Search Space Design}
\paragraph{Profiling SOTA Models}
To design genuinely energy-efficient models, we must first establish how current state-of-the-art (SOTA) architectures perform under strict energy constraints. We evaluated several prominent model families to establish a baseline:

HGNet-V2~\citep{hgnet}, GENet~\citep{genet}, and MobileNetV4~\citep{qin2025mobilenetv4} currently define the energy-accuracy Pareto frontier~\citep{yang2025hidden}. While HGNet-V2 is hand-designed, GENet and MobileNetV4 employ hardware-aware NAS targeting inference latency rather than energy. GENet optimizes for fixed V100 latency budgets, while MobileNetV4 utilizes latency/cost models for mobile hardware (e.g., EdgeTPU). In both cases, physical hardware measurements are relegated to profiling or final benchmarking, rather than acting as a direct search constraint.

We additionally analyzed GPU-Net~\citep{gpunet}, an NVIDIA NAS framework optimizing GPU latency; ZenNAS~\citep{zen} and DeepMAD~\citep{cvpr2023deepmad}, two zero-shot NAS models targeting latency, parameter, and FLOP counts; and two legacy architectures, VoVNet~\citep{vovnet} and HarDNet~\citep{hardnet}, selected specifically to test their original claims of high energy efficiency and low memory traffic.

\paragraph{Methodology}
Following the fairness principles established by~\citet{yang2025hidden}, we evaluated each model across a sweep of batch sizes, recording the minimum energy consumption per image to account for varying hardware utilization rates (as larger models naturally utilize hardware more efficiently at scale). Measurements were conducted on an NVIDIA RTX 5090 using the widely adopted \texttt{nvidia-smi} procedure~\citep{yang2024accurate}. To isolate architectural efficiency and eliminate variations induced by resolution scaling, all tests were strictly bounded to a $224 \times 224$ input size. Pretrained weights were sourced from the HuggingFace \texttt{timm} repository~\citep{rw2019timm}.

\begin{figure}[ht]
  \centering
  \vskip -0.05in
  \includegraphics[width=0.64\linewidth]{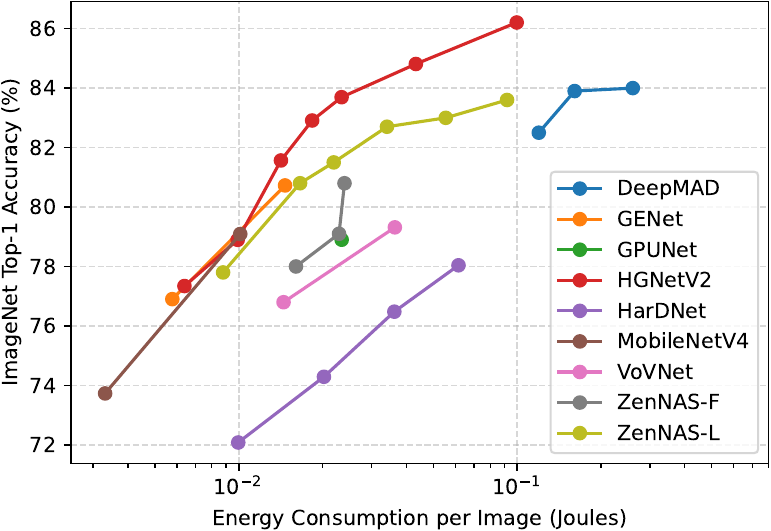}
  \vskip -0.05in
  \caption{Energy Consumption per Image Inference vs. ImageNet 1K Top-1 Accuracy of selected SOTA models, measured on an RTX 5090.}
  \label{fig:profiling_sota}
  \vskip -0.05in
\end{figure}

Fig.~\ref{fig:profiling_sota} illustrates the results. HGNet-V2, GENet, and MobileNetV4 remain the most efficient architectures, with ZenNAS and DeepMAD lagging behind. This confirms that optimizing for proxy metrics like FLOPs or params does not strictly translate to optimal energy efficiency. Hence, we selected the top three model families as our baselines and the structural foundation for our search space.

\paragraph{Search Space Formulation}
Our search space builds upon the One-Shot Aggregation architecture of PP-HGNetV2~\citep{hgnet}, integrated with parameter-efficient design principles from MobileNet~\citep{qin2025mobilenetv4} and GENet~\citep{genet}. The macro-architecture features a specialized multi-layer stem followed by four computational stages. Within these stages, we independently search for optimal depths and monotonically increasing channel widths. At the micro-architectural level, the space explores optimal spatial receptive fields by mixing convolution kernel sizes, alongside varying Squeeze-and-Excitation (SE) reduction factors and the optional deployment of Learnable Affine Blocks (LAB) for feature recalibration. To manage the parameter count and energy footprint at higher tensor depths, the search space permits the structural substitution of standard dense convolutions with lightweight point-wise and depth-wise block operations.

Concretely, each architecture is encoded as a 16-dimensional genotype: eight channel-width genes specifying the input, intermediate, and output widths of the four stages (drawn from 14 discrete widths between 16 and 2048), and eight structural genes (per-stage block counts, the lightweight-block deployment pattern, the stage-wise kernel schedule, the per-block layer count, LAB on/off, and the SE reduction factor). Channel genes are subject to validity constraints—monotonically increasing widths through the network, a per-stage expansion ratio of at most $8\times$, a first-stage input width of at most 96, and a final-to-first-stage output-width ratio within $[8\times, 16\times]$—whose exact enumeration yields 20{,}810 valid channel configurations. Combined with 16{,}200 structural combinations per configuration, the space contains ${\approx}3.4\times10^{8}$ valid architectures. Appendix~\ref{sec:appendix_space} specifies every variable, its allowed values, all constraints, and the genotype-to-network mapping.

%%%%%%%%%%%%%%%%%%%%%%%%%%%%%%%%%%%%%%%%%%%%%%%%%%%%%%%%%%%%%%%%%%%%%%%%%%%%%%%%%%%%%%%%%%%%%%%%%%%%%%
\section{The Zero-Shot Energy Consumption Surrogate}
\subsection{Dataset Generation and Feature Representation}
To train a cross-GPU energy predictor capable of zero-shot generalization, we first constructed a hardware-benchmarked dataset that captures the non-linear relationship between architectural topology and hardware execution.

\paragraph{Architecture Sampling and Fair Measurement} We sampled 2,000 unique network architectures from our search space using Latin Hypercube Sampling (LHS). This minimizes random sampling bias and ensures uniform coverage across the highly multi-dimensional bounds of the space.

We evaluated all 2,000 architectures across seven NVIDIA GPUs: RTX 3090, RTX 4090, RTX 5090, RTX A5000, RTX A6000, L40S, and A100 (40GB). This suite spans consumer, workstation, and datacenter tiers across the Ampere, Ada Lovelace, and Blackwell architectures. Following the fair comparison principles discussed in Section 3~\citep{yang2025hidden}, we tested each model across a sweep of batch sizes. The minimum recorded energy consumption establishes the ground-truth energy cost, $E(a,g)$, for network architecture $a$ on GPU $g$. Appendix~\ref{sec:appendix_cost} accounts for the one-time energy cost of this measurement campaign and its amortisation, together with the cost of the in-loop-measurement alternative that the predictor replaces; Appendix~\ref{sec:appendix_regimes} shows empirically why cheaper measurement regimes cannot substitute for this protocol.

\begin{figure}[ht]
  \centering
  \vskip -0.05in
  \includegraphics[width=0.64\linewidth]{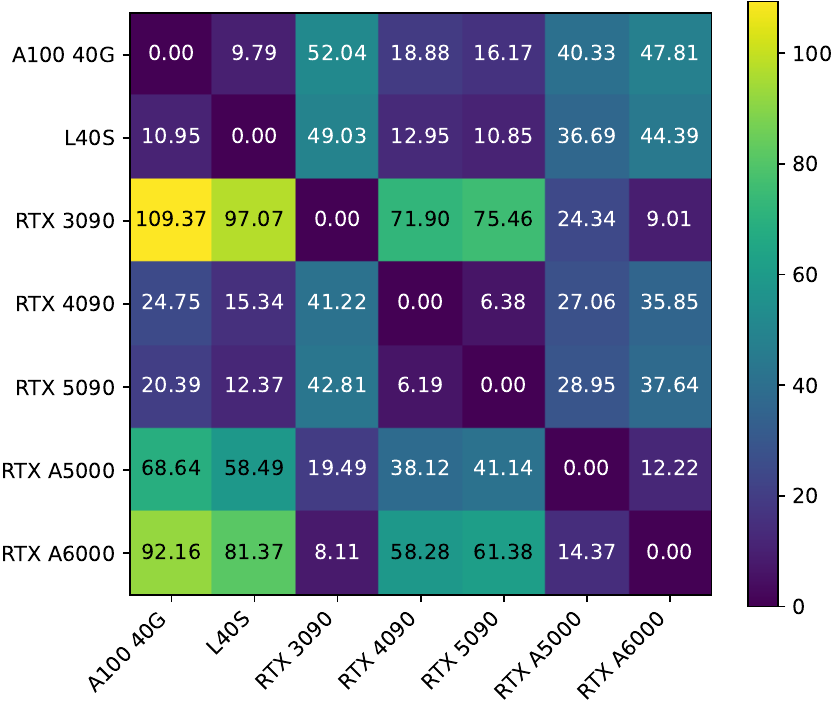}
  \vskip -0.05in
  \caption{Mean Absolute Percentage Error (MAPE) of the energy consumption of the 2,000 sampled architectures on the 7 different GPUs.}
  \label{fig:mape_matrix}
  \vskip -0.05in
\end{figure}

\paragraph{Feature Vector Formulation}
We formulate the predictive task by mapping each architecture-hardware pair into a joint feature vector $x = [x_{arch}, x_{hw}]$:
\begin{itemize}[topsep=0pt,    itemsep=0pt,    parsep=2pt,    partopsep=0pt]
    \item \textbf{Architecture Features ($x_{arch}$):} A 19-dimensional vector comprising the 16 genotype variables that define the macro- and micro-architecture (e.g., channel widths, stage depths, kernel combinations), appended with three offline-calculated graph metrics: parameter count, FLOPs, and total activations.
    \item \textbf{Hardware Features ($x_{hw}$):} A dense continuous vector detailing the target GPU's physical and architectural specifications. Key metrics include Thermal Design Power (TDP), core and memory clock speeds, memory bandwidth, CUDA and Tensor core counts, and theoretical peak FP16/FP32 performance (see Appendix~\ref{sec:appendix_hw} for the complete feature list).
\end{itemize}

This joint representation provides downstream predictors with the necessary context to model both the structural computational complexity of the graph and the specific bandwidth and compute bottlenecks of the target hardware.

\subsection{The Generalization Dichotomy}
\subsubsection{In-Distribution Prediction via Symmetric Gradient Boosting}
\paragraph{Justification for Tree-Based Models}
The joint feature space $x = [x_{arch}, x_{hw}]$ casts cross-device energy prediction as a tabular regression problem with highly heterogeneous distributions, as architectural topologies and hardware metrics operate on vastly different scales.

While deep neural networks excel on unstructured data, Gradient Boosted Decision Trees (GBDTs) offer a stronger inductive bias for unaligned tabular datasets. GBDTs are natively invariant to monotonic feature transformations and effectively capture sharp, non-linear threshold effects.

We select CatBoost~\citep{catboost} as our foundational predictor. Unlike XGBoost~\citep{xgboost} or LightGBM~\citep{lightgbm}, which grow trees asymmetrically, CatBoost builds oblivious (symmetric) decision trees that apply the same splitting criterion across an entire level. For hardware-aware NAS, this symmetry provides strong structural regularization. It forces the model to learn universal feature interactions—such as the balance between parameter count and memory bandwidth—rather than growing isolated, deep branches that overfit to a single training GPU's specific bottlenecks.

\paragraph{Target Transformation and Regularization Strategy}
Because energy consumption $E(a,g)$ spans several orders of magnitude, minimizing loss directly in linear space (Joules) disproportionately penalizes errors on larger models. To stabilize variance and preserve relative architectural ranking, we transform the target variable into logarithmic space.

To prevent overfitting, we restrict the maximum tree depth to 6 and apply strong L2 leaf regularization ($\lambda = 10$). The model is optimized via Root Mean Squared Error (RMSE) for 6,000 iterations with a conservative learning rate ($\alpha = 0.03$), utilizing early stopping on an unseen-architecture validation set to halt training when generalization plateaus.

\paragraph{The Quadrant Evaluation Strategy}
To evaluate generalization boundaries, we partition the dataset into a four-quadrant matrix by crossing architecture novelty with hardware novelty: the training set, Hardware Transfer (seen architectures on unseen GPUs), Software Transfer (unseen architectures on seen GPUs), and the Zero-Shot test quadrant (unseen architectures on unseen GPUs); Appendix~\ref{sec:appendix_quadrant} details the protocol. While the regularized CatBoost model performs robustly on Software Transfer, empirical evaluation reveals an inductive limitation: symmetric trees struggle to extrapolate under extreme Hardware Transfer (e.g., predicting energy on an unseen Blackwell RTX 5090 from Ampere-generation data alone). This bounded extrapolation necessitates a secondary, out-of-distribution predictor.

\subsubsection{Out-of-Distribution Extrapolation via Tabular Transformers}
While symmetric decision trees excel at mapping in-distribution hardware profiles, their orthogonal feature partitioning prevents them from extrapolating continuous scaling laws. When queried with out-of-distribution (OOD) targets, such as generalizing from consumer-grade GPUs to datacenter-tier A100s, tree leaves remain constant beyond their training support, leading to bounded extrapolation. To resolve zero-shot hardware transfer, we introduce a custom model for continuous tabular extrapolation.

\paragraph{Feature Tokenization and Architecture}
Standard Multi-Layer Perceptrons (MLPs) often overfit on tabular data. To enforce structured representation learning, we adopt a Feature-Tokenizer Transformer (FT-Transformer) approach~\citep{FTtransformer}. Instead of processing the joint feature vector $x \in \mathbb{R}^k$ as a flat input, we project each scalar feature $x_i$ into a dense $d$-dimensional embedding $e_i \in \mathbb{R}^d$: $ e_i = w_i x_i + b_i $

We prepend a learnable [CLS] token to this embedding sequence, which is processed by a highly constrained, shallow self-attention encoder (2 layers, 4 attention heads, $d=24$). This compact dimensionality is deliberate; it restricts network capacity to prevent memorization of training hardware profiles and forces the model to learn generalized cross-attention between software constraints and hardware bottlenecks. The final energy prediction is projected via an MLP head.

\paragraph{Training Dynamics and Regularization}
We employ bounded manifold mixup and feature masking to prevent attention collapse and enforce linear transitions in the OOD space (see Appendix~\ref{sec:appendix_ft} for full training dynamics).

\paragraph{Custom Loss and Deep Ensembling}
While the model targets logarithmic energy $\log_{10}(E)$, optimizing in log-space can distort true error magnitudes. We instead use a differentiable Mean Absolute Percentage Error (MAPE) loss computed in linear space:

$$ \mathcal{L} = \frac{1}{B} \sum_{i=1}^{B} \left| \frac{10^{\hat{y}_i} - 10^{y_i}}{10^{y_i} + \epsilon} \right| $$

Optimization utilizes AdamW with weight decay ($\lambda = 10^{-2}$), gradient clipping, and a Cosine Annealing schedule with a 10\% linear warmup. Finally, to smooth the prediction landscape and reduce variance, we deploy a Deep Ensemble of five independent models with varied initializations, averaging their linear-space predictions for the final OOD result.

\subsection{Dynamic Model Routing via PCA Reconstruction Error}
To leverage the complementary strengths of symmetric trees and transformers, we implement a dynamic routing mechanism that evaluates a target GPU $g_{test}$ to select the optimal predictor.

\paragraph{PCA Reconstruction for Anomaly Detection}
We detect anomalies by subspace projection via Principal Component Analysis (PCA) reconstruction error. Restricting PCA to $k < N_{train}$ components captures the dominant structure the known devices share, such as the relationship between core counts and memory bandwidth, and reconstruction error measures a target's departure from it; we use $k=4$, which retains 99\% of the hardware-feature variance.

Let $X_{train} \in \mathbb{R}^{N \times p}$ be the standardized hardware features of the known GPUs. We compute the principal component projection matrix $W \in \mathbb{R}^{p \times k}$. For an unseen target GPU $x_{test}$, we compute its reconstruction $ \hat{x}_{test} = (x_{test} W) W^T $.

The anomaly score is the Mean Squared Error (MSE) of this reconstruction:

$$ E_{recon}(x_{test}) = \frac{1}{p} \sum_{i=1}^{p} (x_{test, i} - \hat{x}_{test, i})^2 $$

If the unseen GPU aligns with familiar hardware, its feature ratios will yield a low $E_{recon}$. Conversely, a novel hardware paradigm or bottleneck will result in a significantly higher reconstruction error.

\paragraph{Non-Parametric Thresholding and Routing Logic}
Selecting an anomaly threshold $\tau$ in a micro-dataset ($N_{train}=6$) requires statistical robustness. Standard parametric thresholds, such as the Z-score ($\mu + z\sigma$), are unsuitable here; a single OOD entry (e.g., the A100) can inflate both the sample mean and variance, masking its own anomalous nature.

We ground our threshold in non-parametric statistics using the median cross-validation reconstruction error, $\tilde{x}_{E}$, which has a high breakdown point and remains immune to extreme spikes. Because MSE is strictly positive and right-skewed in hardware spaces, we apply a multiplicative bound $\tau = 2 \times \tilde{x}_{E}$. This scale-invariant tolerance asserts that a target hardware represents a paradigm shift if its structural divergence is more than double the typical variance observed in the known pool:

$$ \text{Predictor} = \begin{cases} f_{\text{CatBoost}} & \text{if } E_{recon}(x_{test}) \leq 2 \times \tilde{x}_{E} \\ f_{\text{Transformer}} & \text{if } E_{recon}(x_{test}) > 2 \times \tilde{x}_{E} \end{cases} $$

During evaluation, this bound correctly identified similar hardware (e.g., RTX 3090 to A6000) as in-distribution, with errors near the median ($\sim 0.06 - 0.08$). In contrast, the High Bandwidth Memory of the A100 ($0.407$) and the new Blackwell architecture of the RTX 5090 ($0.204$) violated the bound, appropriately triggering the robust Transformer ensemble. The routing is furthermore insensitive to the exact multiplier: sweeping $m \in \{1.0, \dots, 4.0\}$ in $\tau = m \times \tilde{x}_{E}$ leaves all seven leave-one-out routing decisions unchanged throughout $m \in [1.25, 2.5]$, so the chosen $m=2$ lies inside a stable region rather than near a decision boundary (Appendix~\ref{sec:appendix_sens}).

\subsection{Zero-Shot Energy Prediction Results}
We evaluate the energy prediction pipeline in a leave-one-GPU-out setting. For each target GPU in turn, every energy measurement taken on that GPU is withheld: the predictors are trained only on the remaining six GPUs, early stopping is supervised only by unseen architectures on those six GPUs (Appendix~\ref{sec:appendix_quadrant}), and no hyperparameter is tuned against the target. The target's hardware specifications are the only information about it that the pipeline consults, exactly as in deployment. Each reported result is then computed on the 400 held-out architectures measured on the withheld GPU---architectures never seen during training on any GPU---so the numbers in Table~\ref{tab:zero_shot_energy} reflect simultaneous transfer to unseen hardware and unseen architectures. As the table shows, relying on a single predictive model leads to significant failure modes under hardware distribution shifts.

\paragraph{The Failure of Standalone Predictors}
The symmetric decision tree (CatBoost) achieves high precision on in-distribution generational transfers—such as 4.80\% MAPE on the L40S and 6.25\% on the RTX 4090—but fails to extrapolate to architectural anomalies. When tested on the High Bandwidth Memory of the datacenter A100 or the Blackwell-based RTX 5090, CatBoost performance degrades significantly, with MAPE values reaching 41.59\% and 26.53\%, respectively.

Conversely, the Tabular Transformer ensemble handles these OOD shifts well, maintaining error rates below 10\% for the A100 and RTX 5090. However, this flexibility sacrifices local precision on familiar hardware; the network suffers $>$20\% MAPE on standard workstation cards like the RTX A5000 and A6000, likely due to its inability to capture the sharp, non-linear thresholds of more standard hardware.

\begin{table}[h!]
  \caption{Zero-Shot Energy Prediction Performance on Unseen Hardware}
  \label{tab:zero_shot_energy}
  \centering
  \small
  \begin{tabular}{lllrrr}
    \toprule
    & & & \multicolumn{3}{c}{Predictor Configuration (MAPE / Spearman)} \\
    \cmidrule(r){4-6}
    Target GPU  & $E_{recon}$ & Anomaly & CatBoost Only & Transformer Only & \textbf{MOSA (Routed)} \\
    \midrule
    A100 40GB     &  0.407  & Outlier & 41.59\% / 0.992 & \textbf{ 7.97\% / 0.988} & \textbf{ 7.97\% / 0.988} \\
    RTX 3090      &  0.085  & Inlier  & \textbf{ 7.71\% / 0.998} &  6.99\% / 0.996 & \textbf{ 7.71\% / 0.998} \\
    RTX 4090      &  0.056  & Inlier  & \textbf{ 6.25\% / 0.998} & 15.81\% / 0.997 & \textbf{ 6.25\% / 0.998} \\
    RTX 5090      &  0.204  & Outlier & 26.53\% / 0.997 & \textbf{ 9.93\% / 0.997} & \textbf{ 9.93\% / 0.997} \\
    L40S          &  0.081  & Inlier  & \textbf{ 4.80\% / 0.996} & 19.71\% / 0.996 & \textbf{ 4.80\% / 0.996} \\
    RTX A5000     &  0.061  & Inlier  & \textbf{ 9.86\% / 0.996} & 22.27\% / 0.997 & \textbf{ 9.86\% / 0.996} \\
    RTX A6000     &  0.068  & Inlier  & \textbf{ 9.69\% / 0.997} & 22.43\% / 0.997 & \textbf{ 9.69\% / 0.997} \\
    \bottomrule
  \end{tabular}
\end{table}

\paragraph{The Success of the MOSA Router}
The PCA-based dynamic routing mechanism resolves this performance gap. By identifying the A100 and RTX 5090 as statistical outliers based on reconstruction error, the router dispatches these cases to the Transformer ensemble while maintaining high-precision CatBoost routing for standard hardware.

This unified MOSA predictor bounds zero-shot MAPE to $\sim10\%$ or lower across the entire heterogeneous GPU suite. Crucially for NAS, the routed predictor maintains an exceptional Spearman rank correlation (above 0.98), ensuring that the relative energy efficiency ordering of candidate architectures is preserved regardless of hardware constraints. Since both predictors preserve ranking almost perfectly, the router's contribution is absolute calibration—precisely the property that Absolute Hardware Bounding (Section~\ref{sec:search}) consumes; Appendix~\ref{sec:appendix_bounding} quantifies the cost of miscalibrated bounding at the selection level and compares against few-shot on-device calibration at matched budgets.

\begin{figure}[ht]
  \centering
  \vskip -0.05in
  \includegraphics[width=\linewidth]{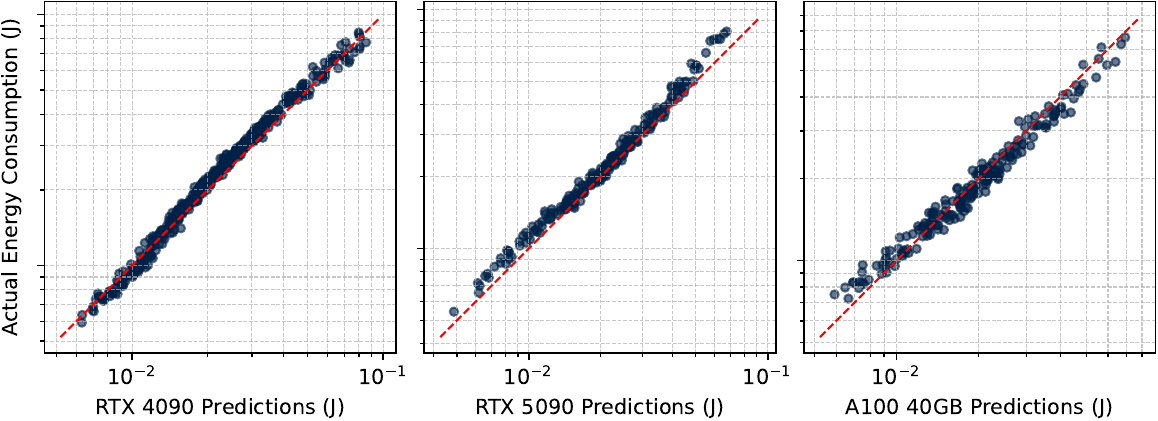}
  \vskip -0.05in
  \caption{Predicted v.s. Actual model energy consumption on RTX 4090, RTX 5090 and A100 40GB.}
  \vskip -0.05in
  \label{fig:pred_results}
\end{figure}

%%%%%%%%%%%%%%%%%%%%%%%%%%%%%%%%%%%%%%%%%%%%%%%%%%%%%%%%%%%%%%%%%%%%%%%%%%%%%%%%%%%%%%%%%%%%%%%%%%%%%%
\section{Robust Zero-Shot Accuracy Proxy Ensembles}
\label{sec:proxies}

Zero-Cost (ZC) proxies evaluate the theoretical potential of an untrained network $f(x; \theta_0)$ using a single minibatch of data. However, ZC proxy effectiveness is highly search-space dependent. Relying on a single proxy also leaves evolutionary search free to exploit that proxy's algorithmic blind spots, risking candidates that maximize one theoretical metric without balanced capacity across the properties practical accuracy depends on.

\paragraph{Empirical Proxy Selection}
To identify optimal predictive signals for our search space, we uniformly sampled 100 architectures and trained them for 12 epochs on ImageNet-1K to establish a ground-truth accuracy ranking. We then evaluated seven state-of-the-art ZC proxies against this benchmark.

\begin{table}
  \caption{Rank correlation between zero-cost proxy scores and the target ranking. Zen achieves the strongest correlation, followed by NASWOT and NEAR, while BT shows a negative correlation.}
  \label{tab:proxy-rank-correlations}
  \centering
  \begin{tabular}{lrr}
    \toprule
    Proxy & Spearman $\rho$ & Kendall $\tau$ \\
    \midrule
    Zen~\citep{zen}    & \textbf{0.8747} & \textbf{0.7195} \\
    NEAR~\citep{near}   & \textbf{0.7149} & \textbf{0.5328} \\
    EPE~\citep{epe_nas}     &       0.2601     &  0.1697 \\
    AZ\_EXP~\citep{aznas} & 0.0972 & 0.0631 \\
    AZ\_TRA~\citep{aznas} & -0.0587 & -0.0401 \\
    NASWOT~\citep{naswot} & \textbf{0.8084} & \textbf{0.6095} \\
    ZiCO~\citep{zico}   & 0.0947 & 0.0622 \\
    \bottomrule
  \end{tabular}
  \vskip -0.2in
\end{table}

As shown in Table~\ref{tab:proxy-rank-correlations}, gradient- and Jacobian-based trainability proxies (ZiCo, AZ-NAS) collapse below $\rho = 0.10$ in our space—typical of heterogeneous macro-architectures, where mixing dense and depthwise blocks makes raw gradient magnitudes incomparable across models—whereas three capacity metrics correlate strongly: Zen-Score (perturbation amplification, $\rho=0.87$), NASWOT (spatial linear separability, $\rho=0.81$), and NEAR (activation-rank expressivity, $\rho=0.71$).

\paragraph{Log Z-Score Aggregation}
While Zen, NASWOT, and NEAR each provide a strong signal, their inter-proxy rank correlation over our 2,000-sample pool is only 0.70--0.80: a candidate can rank highly on one capacity axis while lagging on another. We therefore combine them with a simple, training-free aggregation: each proxy $p_i \in \{\text{Zen, NASWOT, NEAR}\}$ is normalized to a z-score $z_i(a) = (p_i(a) - \mu_i)/\sigma_i$ using population statistics of the 2,000-sample pool, and the composite sums the logarithms of the shifted z-scores, where $K$ ensures strict positivity:
$$ S_{accuracy}(a) = \sum_{i \in \{\text{Zen, NASWOT, NEAR}\}} \log(z_i(a) + K) $$
The logarithm down-weights candidates with a pronounced deficit on any single axis, encouraging balanced competency across expressivity, spatial separability, and channel independence. The composite matches the standalone Zen proxy's fidelity ($\rho = 0.86$ on the 100-sample subset) while remaining free of fragile hyperparameters—its ranking is flat over $K \in [2,12]$ and stable under 200 random proxy weightings—and it transfers to full training length, ordering the seven fully trained (300-epoch) MOSA models perfectly ($\rho = \tau = 1.0$; Appendix~\ref{sec:appendix_sens}). Since the energy objective already bounds the most direct exploitation route (inflating capacity-correlated scores through sheer scale), the aggregation acts as a zero-cost balance requirement complementing that pressure.

%%%%%%%%%%%%%%%%%%%%%%%%%%%%%%%%%%%%%%%%%%%%%%%%%%%%%%%%%%%%%%%%%%%%%%%%%%%%%%%%%%%%%%%%%%%%%%%%%%%%%%
\section{End-to-End Architecture Search \& Final Results}
\label{sec:search}
\subsection{Fast Evolutionary Search via Zero-Shot Predictors}
Equipped with our cross-GPU energy predictor and robust accuracy proxy ensemble, the HW-NAS problem reduces to an offline optimization task. We utilize the Non-Dominated Sorting Genetic Algorithm (NSGA-II)~\citep{nsga2} to navigate the discrete topology of the search space.

\paragraph{Absolute Hardware Bounding via Zero-Shot Prediction}
Because our routed energy predictor maintains a zero-shot MAPE below 10\%, we can introduce Absolute Hardware Bounding. Rather than exploring a generic Pareto front, practitioners can define a strict energy budget $C_{max}$ for an unbenchmarked target GPU. Any candidate that exceeds this prediction bound is immediately discarded. This tightly confines the search to the viable operational envelope of the target hardware. Because MAPE is a mean rather than a worst-case bound, deployments with strict caps can additionally retain only candidates satisfying $\hat{E}(a,g) \leq 0.9\,C_{max}$, which guarantees $E \leq C_{max}$ whenever an individual under-prediction does not exceed 10\%; the small Pareto set of finalists is then physically validated on the target before deployment. Appendix~\ref{sec:appendix_bounding} analyses bounding under prediction uncertainty in detail.

\paragraph{Multi-Objective Optimization Pipeline}
The evolutionary search initializes with a uniformly sampled population of $N=200$ architectures. Over $G=64$ generations, the algorithm seeks the Pareto-optimal set of architectures $a^*$ that maximizes our aggregated accuracy proxy $S_{accuracy}(a)$ while minimizing predicted energy consumption:

$$ a^* \in \underset{a \in \mathcal{A}}{\text{argmin}} \begin{bmatrix} -S_{accuracy}(a) \\ \hat{E}(a, g_{target}) \end{bmatrix} \quad \text{s.t.} \quad \hat{E}(a, g_{target}) \leq C_{max} $$

To generate offspring, we select the top 50 non-dominated elites from each generation based on crowding distance. We apply a hybrid generation strategy using discrete categorical mutations, block-level crossovers, stage-group crossovers, and uniform random injections to maintain global exploration and prevent convergence in local minima.

\paragraph{Sub-30 Minute Evaluation Cache}
Evaluating a single generation in standard HW-NAS often requires on-device latency measurements or partial network training, consuming hundreds of GPU hours. In contrast, MOSA evaluates candidates exclusively via forward-pass mathematical proxies and tabular predictors. We further accelerate this process by implementing a persistent cache that hashes the 16-dimensional architectural genome. Because the predictive models are lightweight and duplicate evaluations are cached, the entire 64-generation multi-objective search—evaluating thousands of networks—completes offline in under 30 minutes on a single consumer workstation. Appendix~\ref{sec:appendix_space_vs_search} verifies that the searched candidates dominate the raw sampling pool of the same space at every energy budget, attributing the final gains to the search rather than the search space alone.

\subsection{Final Results}
\paragraph{Standard Training Recipe}
To isolate architectural quality, all baseline and candidate models are trained from scratch using a standard recipe~\citep{rw2019timm} (refer to Appendix~\ref{sec:appendix_recipe} for more detail).

\paragraph{Results on ImageNet 1K}
We evaluate the MOSA-discovered architectures targeting the NVIDIA RTX 5090. Following the offline search, we physically validate the true energy consumption of the selected models on the target hardware.

The MOSA-searched models successfully establish a new energy-accuracy Pareto frontier. At an identical energy budget, our architectures achieve a +2.5\% improvement in ImageNet Top-1 accuracy over the most efficient baselines. Conversely, when matching baseline accuracy, MOSA models reduce absolute energy consumption by approximately 40\%. These empirical gains validate that explicitly constraining architecture search via strict, zero-shot energy prediction yields fundamentally more efficient topologies than optimizing for latency or FLOPs alone.

\begin{figure}[ht]
  \centering
  \vskip -0.05in
  \includegraphics[width=0.64\linewidth]{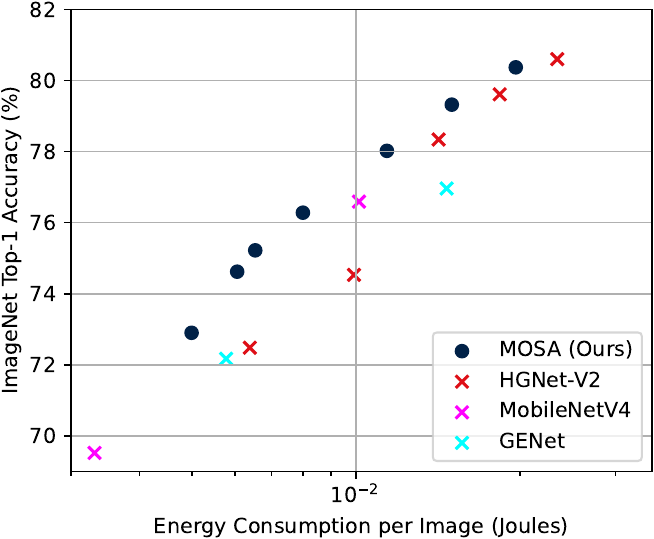}
  \vskip -0.05in
  \caption{Energy v.s. Accuracy of MOSA (ours) and baseline models (HGNet-V2, GENet, MobileNetV4), all trained from scratch with the identical 300-epoch recipe.}
  \vskip -0.1in
  \label{fig:final_results}
\end{figure}

We emphasize the comparison scope: Figure~\ref{fig:final_results} compares \emph{architectures} under one identical training investment, whereas publicly released checkpoints (Figure~\ref{fig:profiling_sota}) embed per-model training pipelines with substantially larger budgets—for instance, the published MobileNetV4-Conv-S result uses a 9{,}600-epoch schedule versus our unified 300-epoch budget, and training-recipe effects alone can exceed the resulting accuracy gaps~\citep{wightman2021rsb}. Such investments are architecture-agnostic and would shift all operating points upward together. Appendix~\ref{sec:appendix_baselines} details the comparability scope and the published baselines' training configurations.

\paragraph{Limitations}
Our cross-hardware claims are established for NVIDIA GPUs (seven devices spanning three architecture generations); extending the hardware encoding to other accelerator classes (TPUs, mobile NPUs) requires vendor-neutral features and representative training hardware, and is not demonstrated here. The PCA routing threshold and the proxy selection are fitted on small samples and should be refitted when the hardware pool or search space changes materially. Accuracy proxies are validated against 12-epoch training on 100 architectures, with full-training consistency confirmed on the seven fully trained models ($\rho=1.0$, $n=7$). Energy is measured via the GPUs' built-in sensors following the validated procedure of~\citet{yang2024accurate}, using steady-state batch-size sweeps; deployed finalists are additionally physically validated on the target.

%%%%%%%%%%%%%%%%%%%%%%%%%%%%%%%%%%%%%%%%%%%%%%%%%%%%%%%%%%%%%%%%%%%%%%%%%%%%%%%%%%%%%%%%%%%%%%%%%%%%%%
\section{Conclusion}
We introduce MOSA, a strictly zero-shot framework that eliminates the need for physical hardware calibration. MOSA utilizes a PCA-based anomaly router for highly accurate (<10\% MAPE) cross-hardware energy prediction, alongside a training-free Log Z-score aggregation of multiple proxies to robustly estimate accuracy. This dual zero-shot approach enables Absolute Hardware Bounding, discovering Pareto-optimal architectures entirely offline in under 30 minutes. Evaluated on ImageNet-1K, MOSA delivers models consuming 40\% less energy or achieving 2.5\% higher accuracy than highly efficient baselines.

\bibliographystyle{plainnat}
\bibliography{refs}

%%%%%%%%%%%%%%%%%%%%%%%%%%%%%%%%%%%%%%%%%%%%%%%%%%%%%%%%%%%%
\newpage
\appendix
\section{Hardware Features} \label{sec:appendix_hw}
\begin{table}[h]
\centering
\small
\caption{GPU hardware features used by the energy predictor.}
\label{tab:gpu-hardware-features}
\begin{tabular}{lll}
\toprule
\textbf{Category} & \textbf{Feature} & \textbf{Description} \\
\midrule
Power & \texttt{tdp\_W} & Thermal design power in watts \\
\midrule
Compute & \texttt{sm\_count} & Number of streaming multiprocessors \\
resources & \texttt{cuda\_cores} & Number of CUDA cores \\
& \texttt{tensor\_cores} & Number of tensor cores \\
& \texttt{sm\_clock\_MHz} & Streaming multiprocessor clock frequency \\
\midrule
Peak & \texttt{cuda\_core\_pk\_32bit\_GFLOPS} & Peak FP32 CUDA-core throughput \\
compute & \texttt{cuda\_core\_pk\_16bit\_GFLOPS} & Peak FP16 CUDA-core throughput \\
& \texttt{tensor\_core\_pk\_32bit\_GFLOPS} & Peak tensor-core FP32/TF32 throughput \\
& \texttt{tensor\_core\_pk\_16bit\_GFLOPS} & Peak tensor-core FP16/BF16 throughput \\
\midrule
Memory & \texttt{l2\_cache\_size\_MB} & L2 cache size \\
and cache & \texttt{total\_vram\_GB} & Total GPU memory capacity \\
& \texttt{mem\_clock\_MHz} & Memory clock frequency \\
& \texttt{bus\_width\_bits} & Memory bus width \\
& \texttt{mem\_bw\_MBps} & Theoretical memory bandwidth \\
\bottomrule
\end{tabular}
\end{table}

\section{Standard Training Recipe} \label{sec:appendix_recipe}
All baseline and searched architectures are trained on ImageNet at $224 \times 224$ resolution using the same standardized recipe to ensure a fair comparison. We train for 300 epochs with AdamW, a cosine learning-rate schedule, an initial learning rate of $10^{-3}$, weight decay of 0.05, and a 15-epoch warmup period. Training uses distributed data parallelism with a fixed per-GPU batch size, WebDataset-based ImageNet loading, pinned memory, 20 data-loading workers, channels-last memory layout, and PyTorch compilation with the Inductor backend to improve throughput. Mixed-precision training is performed with bfloat16 automatic mixed precision. To improve generalization, we apply a strong augmentation and regularization pipeline consisting of RandAugment, random resized interpolation, Mixup with $\alpha=0.8$, CutMix with $\alpha=1.0$, random erasing with probability 0.25, binary cross-entropy loss, stochastic depth with drop-path rate 0.1, gradient clipping at 5.0, and exponential moving average of model weights with decay 0.9998. This recipe is used unchanged across both baseline models and MOSA-discovered architectures, so that differences in accuracy and measured energy consumption primarily reflect architectural differences rather than training-procedure variation.

\section{FT Transformer Training Dynamics and Regularization} \label{sec:appendix_ft}
To handle heavy-tailed tabular distributions, we apply $\log_{10}$ transformations to magnitude-varying features (e.g., FLOPs, activations, VRAM, and memory bandwidth) before global standardization. To bridge the interpolation gap between hardware clusters in the feature space, we employ a specific regularization strategy:
\begin{itemize}[topsep=0pt,    itemsep=0pt,    parsep=2pt,    partopsep=0pt]
    \item \underline{Bounded Manifold Mixup:} With probability $p=0.20$, we interpolate between random architecture/GPU pairs: $\tilde{x} = \lambda x_i + (1-\lambda) x_j$, where $\lambda \sim \text{Beta}(0.2, 0.2)$. This forces the model to learn linear transitions in the OOD space. To ensure convergence on the true data manifold, Mixup is faded out during the final 20\% of training.
    \item \underline{Feature Masking:} We stochastically zero out entire input features to prevent the attention mechanism from collapsing onto a single dominant metric, such as peak theoretical FLOPS.
\end{itemize}

\section{Quadrant Evaluation Protocol} \label{sec:appendix_quadrant}
To evaluate the generalization boundaries of each predictor, we partition the measured dataset into four quadrants, crossing architecture novelty with hardware novelty:
\begin{enumerate}[topsep=0pt,    itemsep=0pt,    parsep=2pt,    partopsep=0pt]
    \item \underline{Training Set:} Seen architectures on seen GPUs.
    \item \underline{Hardware Transfer (Val A):} Seen architectures evaluated on entirely unseen GPUs.
    \item \underline{Software Transfer (Val B):} Unseen architectures evaluated on seen GPUs.
    \item \underline{Zero-Shot (Test):} Unseen architectures evaluated on unseen GPUs.
\end{enumerate}
Of the 2{,}000 sampled architectures, 1{,}600 serve as seen and 400 are held out as unseen. The training quadrant fits the predictors and the Software-Transfer quadrant supervises early stopping; all zero-shot results (Table~\ref{tab:zero_shot_energy}) are computed exclusively on the fourth quadrant under leave-one-GPU-out cross-validation, so neither the target GPU nor the test architectures influence training in any way.

\section{ZC Proxy Scores v.s. Test Training Accuracy} \label{sec:appendix_proxy_scatter}
\begin{figure}[ht]
  \centering
  \vskip -0.05in
  \includegraphics[width=\linewidth]{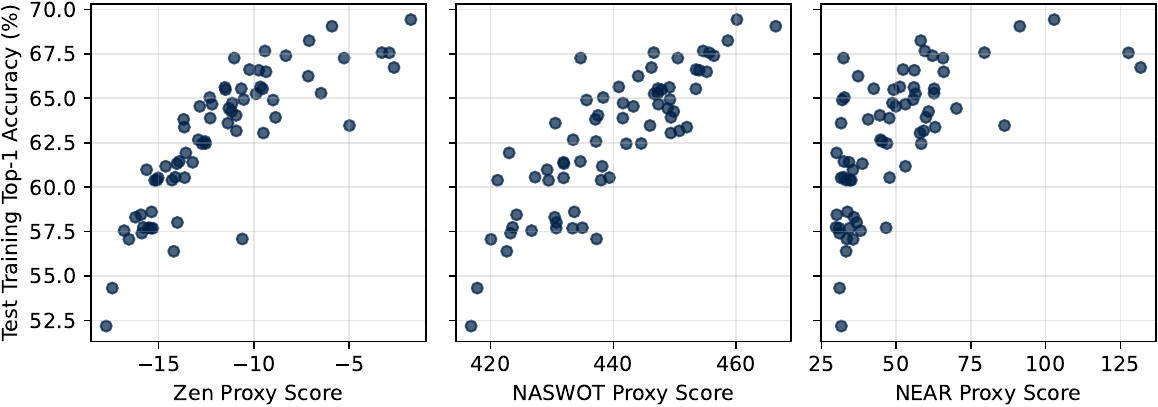}
  \vskip -0.05in
  \caption{Zen, NASWOT, and NEAR proxy scores v.s. the 12-epoch test training accuracy}
  \vskip -0.05in
  \label{fig:proxy_scatter}
\end{figure}

\section{Complete Search-Space Specification} \label{sec:appendix_space}
Each architecture is a 16-dimensional genotype $g_0, \dots, g_{15}$. Table~\ref{tab:space-spec} lists every variable and its allowed values; the constraints and derived quantities follow.

\begin{table}[h]
\centering
\small
\caption{Search-space variables. Genes $g_0$--$g_7$ are channel widths; $g_8$--$g_{15}$ are structural choices.}
\label{tab:space-spec}
\begin{tabular}{lll}
\toprule
\textbf{Gene(s)} & \textbf{Variable} & \textbf{Allowed values} \\
\midrule
$g_0$ & Stage-1 input/intermediate width & $\{16, 32, 48, 64, 96\}$ (constrained to $\leq 96$) \\
$g_1$--$g_7$ & Stage in/intermediate/out widths & $\{16, 32, 48, 64, 96, 128, 192,$ \\
 & & $\phantom{\{}256, 384, 512, 768, 1024, 1536, 2048\}$ \\
$g_8$ & Stage-1 block count & $\{1, 2\}$ \\
$g_9$ & Stage-2/4 (shared) block count & $\{1, 2, 3\}$ \\
$g_{10}$ & Stage-3 block count & $\{1, 2, 3, 4, 5, 6\}$ \\
$g_{11}$ & Lightweight-block pattern (stages 1--4) & $\{[\text{F,T,T,T}], [\text{F,F,T,T}], [\text{F,F,F,T}]\}$ \\
$g_{12}$ & Kernel-size schedule (stages 1--4) & $\{[3,3,3,5], [3,3,5,5], [3,5,5,5]\}$ \\
$g_{13}$ & Layers per aggregation block & $\{2, 3, 4, 5, 6\}$ \\
$g_{14}$ & Learnable Affine Blocks & $\{\text{on}, \text{off}\}$ \\
$g_{15}$ & SE reduction factor & $\{0.25, 0.375, 0.5, 0.625, 0.75\}$ \\
\bottomrule
\end{tabular}
\end{table}

\paragraph{Channel-validity constraints} (i) widths increase monotonically through the network: $g_1 > g_0$, $g_3 > g_1 \geq g_2$, $g_5 > g_3 \geq g_4$, $g_7 > g_5 \geq g_6$, and intermediate widths increase across stages ($g_0 < g_2 < g_4 < g_6$); (ii) each stage's expansion ratio is at most $8\times$; (iii) the first-stage width satisfies $g_0 \leq 96$; (iv) the final-to-first-stage output ratio satisfies $8 \leq g_7/g_1 \leq 16$. Exact enumeration under these constraints yields \textbf{20{,}810} valid channel configurations. The structural genes contribute $2 \times 3 \times 6 \times 3 \times 3 \times 5 \times 2 \times 5 = 16{,}200$ combinations, for a total of $20{,}810 \times 16{,}200 \approx 3.37 \times 10^{8}$ valid architectures.

\paragraph{Derived quantities} The stem's intermediate width follows the first-stage width via the fixed map $\{16{:}16,\ 32{:}24,\ 48{:}32,\ 64{:}32,\ 96{:}48\}$; the classifier-head hidden width is 1024 if the final-stage output width is below 512 and 2048 otherwise; lightweight blocks and kernel sizes follow the stage-wise patterns of $g_{11}$/$g_{12}$ rather than independent per-stage choices. The energy predictor consumes the 16 genotype variables plus parameter count, FLOPs, and total activations (the 19-dimensional $x_{arch}$ of Section 4.1).

\section{Sensitivity and Robustness Analyses} \label{sec:appendix_sens}

\paragraph{PCA routing-threshold sweep} Table~\ref{tab:pca-sweep} reports the leave-one-out routing decision of every GPU as the threshold multiplier $m$ in $\tau = m \times \tilde{x}_E$ varies. Decisions are identical throughout $m \in [1.25, 2.5]$. At the conservative extreme ($m=1.0$) the heavily factory-overclocked RTX 3090 is additionally flagged as an outlier; at $m \geq 3.0$ the RTX 5090 becomes an inlier while the A100 remains an outlier at every tested multiplier.

\begin{table}[h]
\centering
\small
\caption{Routing decisions (O = outlier $\rightarrow$ Transformer, I = inlier $\rightarrow$ CatBoost) under threshold multipliers $m$. The deployed setting is $m=2$.}
\label{tab:pca-sweep}
\begin{tabular}{lrccccccc}
\toprule
Held-out GPU & $E_{recon}$ & $m{=}1.0$ & $m{=}1.25$ & $m{=}1.5$ & $m{=}2.0$ & $m{=}2.5$ & $m{=}3.0$ & $m{=}4.0$ \\
\midrule
A100 40GB & 0.407 & O & O & O & O & O & O & O \\
RTX 5090  & 0.204 & O & O & O & O & O & I & I \\
RTX 3090  & 0.085 & O & I & I & I & I & I & I \\
L40S      & 0.081 & I & I & I & I & I & I & I \\
RTX A6000 & 0.068 & I & I & I & I & I & I & I \\
RTX A5000 & 0.061 & I & I & I & I & I & I & I \\
RTX 4090  & 0.056 & I & I & I & I & I & I & I \\
\bottomrule
\end{tabular}
\end{table}

\paragraph{Composite-score hyperparameters} On the 100-architecture / 12-epoch ground truth, the composite's Spearman correlation is flat over the shift constant, $\rho \in [0.862, 0.865]$ for $K \in \{2, 3, 4, 6, 8, 12\}$, with the worst true accuracy inside the composite's top-20 selection identical at every $K$. Across 200 random weightings of the three proxies drawn log-uniformly from $[0.25, 2.5]^3$, $\rho$ stays within $[0.81, 0.89]$ (median 0.86) and the top-20 selection is invariant in every setting. The aggregation therefore contains no tuned hyperparameter to overfit—in contrast to learned multi-proxy estimators.

\paragraph{Validation at full training length} The seven MOSA architectures trained with the complete 300-epoch recipe reach $[72.90, 74.62, 75.22, 76.28, 78.02, 79.32, 80.37]\%$ Top-1, with composite scores $[3.5784,$ $3.8303, 3.9254, 4.1311, 4.3061, 4.6164, 4.9281]$. The proxy ordering is preserved without a single inversion: Spearman $\rho = 1.000$, Kendall $\tau = 1.000$ (Pearson $r = 0.99$). While $n=7$ limits statistical power, this confirms that the 12-epoch validation protocol transfers to the final training setting.

\section{Absolute Hardware Bounding under Prediction Uncertainty} \label{sec:appendix_bounding}

\paragraph{Guard band} A point prediction with ${\leq}10\%$ MAPE is not a worst-case certificate. For a hard cap $C_{max}$, retaining only candidates with $\hat{E}(a,g) \leq 0.9\,C_{max}$ guarantees $E \leq C_{max}$ whenever the individual under-prediction does not exceed 10\% of the true value. Our intended deployment workflow is: (i) search tens of thousands of candidates with the zero-shot predictor, applying the guard band when the cap is strict; (ii) retain a small Pareto set near the operating budget; (iii) physically measure only these finalists on the target before deployment, which certifies compliance.

\paragraph{Cost of miscalibrated bounding} Both predictors preserve candidate ranking almost perfectly (Spearman $\geq 0.99$, Table~\ref{tab:zero_shot_energy}), so an unconstrained search is largely insensitive to routing; the router's contribution is calibration, which budget-constrained selection consumes. In a fixed-candidate-pool experiment on the held-out A100—where CatBoost-only reaches 41.59\% MAPE—selecting the best-scoring architecture under an energy budget with CatBoost-only falsely excludes ${\approx}42\%$ of truly feasible candidates and utilises only ${\approx}68\%$ of the budget, forfeiting 0.37 composite-score points relative to a measured-energy oracle; routed selection reduces this to ${\approx}1.5\%$ false exclusions, ${\approx}93\%$ budget utilisation, and 0.075 score regret (averaged over nine budget levels).

\paragraph{Comparison to few-shot calibration} Methods such as HELP and PlatformX assume few-shot on-device measurements; the axis MOSA removes is target-device access. Simulating the strongest cheap calibrator—a scalar log-offset fitted on $k$ architectures measured on the target—shows that on the A100, a 10-measurement calibration does not improve on routed zero-shot prediction (8.3\% vs.\ 8.1\% MAPE in our held-out simulation): the routed predictor's residual OOD error is not a correctable global bias, i.e., zero-shot already sits at the few-shot-calibration frontier there. On in-distribution targets, ${\approx}10$ measurements buy a few MAPE points and can be applied as an optional calibration mode within the same pipeline when device access exists.

\section{Measurement-Regime Ablation: Why Cheap Energy Measurement Cannot Guide the Search} \label{sec:appendix_regimes}

A natural question is whether one could simply measure energy approximately during the search—e.g., while executing the accuracy proxy's forward pass—instead of learning a predictor. We measured four MobileNetV4 models on an RTX 5090 under five regimes of increasing rigour, all at fp16 so that numerical precision is constant and each step isolates one factor:
\begin{enumerate}[topsep=0pt, itemsep=0pt, parsep=2pt, partopsep=0pt]
    \item \underline{Single forward pass:} batch size 1, one forward pass in plain PyTorch \texttt{eval()}, with power recorded during just that pass (reported for the first invocation and for warmed repeats).
    \item \underline{Batch-1 steady state:} batch size 1 in plain PyTorch, measured over a ${\geq}10$\,s / ${\geq}12$-batch steady-state window after ${\geq}5$\,s warm-up (the protocol's window rule).
    \item \underline{PyTorch batch sweep:} regime 2 repeated across a batch-size sweep, reporting the energy-optimal point.
    \item \underline{TensorRT, batch 1:} batch size 1 compiled with the deployment stack, same steady-state window.
    \item \underline{Full protocol:} TensorRT with a batch-size sweep to the energy-minimal operating point under stability-based stopping (the protocol of Section 4.1).
\end{enumerate}

\begin{table}[h]
\centering
\small
\caption{Per-image energy (mJ) of MobileNetV4 models under the five measurement regimes (RTX 5090, all fp16).}
\label{tab:regimes}
\begin{tabular}{lrrrrl}
\toprule
Measurement regime & Conv-S & Conv-M & Conv-M & Conv-L & Error vs.\ protocol \\
\midrule
Input resolution & 224 & 224 & 256 & 256 & --- \\
\midrule
1a. Single pass, first invocation & 114{,}532 & 241{,}790 & 235{,}909 & 227{,}371 & ${\sim}10^4\times$ \\
1b. Single pass, warmed (mean of 4) & 134 & 232 & 222 & 299 & 12--41$\times$ \\
2. Batch 1, steady state, PyTorch & 188 & 329 & 323 & 451 & 19--57$\times$ \\
3. Best over batch sweep, PyTorch & 10.3 & 30.3 & 36.9 & 61.3 & 2.6--3.2$\times$ \\
4. Batch 1, steady state, TensorRT & 26.3 & 49.9 & 51.4 & 82.5 & 3.5--8$\times$ \\
5. Full protocol (optimal batch size) & \textbf{3.27} & \textbf{10.38} & \textbf{13.29} & \textbf{23.67} & 1.0$\times$ \\
\bottomrule
\end{tabular}
\end{table}

Three observations. (i) The literal ``record power during the proxy's forward pass'' measurement is unusable: a 3--6\,ms pass is far below the temporal resolution of GPU power telemetry (${\sim}10$--50\,Hz with internal averaging; see~\citealp{yang2024accurate}), yielding values 12--41$\times$ too high once warm, ${\sim}10^4\times$ too high on first invocation, and up to ${\sim}30\%$ spread between identical repeats. (ii) Cheaper steady-state variants remain miscalibrated relative to deployment-representative values by 2.6--57$\times$ depending on operating point and stack, and can invert rankings between nearby configurations: at batch size 1, the 256-px Conv-M measures as \emph{cheaper} than the 224-px variant, whereas the protocol shows it costs $+28\%$. (iii) The full protocol takes ${\approx}5$--20 minutes per architecture \emph{on the target device}; across a search's candidate evaluations this is the 44--178 target-GPU-day figure of Appendix~\ref{sec:appendix_cost}, versus milliseconds per candidate—without target access—for the zero-shot predictor. Incidentally, this rerun independently reproduced the protocol's published Figure~\ref{fig:profiling_sota} energy values within $\pm 2.4\%$, confirming measurement stability across separate campaigns.

\section{Measurement-Campaign Cost Accounting} \label{sec:appendix_cost}
The one-time 2{,}000-architecture $\times$ 7-GPU campaign consumed a conservative lower bound of ${\approx}123$\,kWh (per-GPU campaigns 13--26\,kWh), reconstructed from logged GPU power over the mandatory 15-second active measurement windows across all tested batch sizes: 14{,}000 measured architecture--GPU pairs at ${\approx}8.8$\,Wh per pair (${\approx}61.5$\,Wh per architecture across all seven GPUs). This excludes host power, TensorRT engine compilation, idle intervals, and orchestration overheads.

The relevant comparison is the repeated cost the surrogate replaces. The nominal search configuration evaluates $200 \times 64 = 12{,}800$ candidates before caching; applying the measurement protocol to these candidates on one target GPU would consume ${\approx}12{,}800 \times 8.8\,\text{Wh} \approx 112.5$\,kWh \emph{per search}, so the dataset cost is amortised within approximately two searches—after which it is reusable for further searches and previously unseen NVIDIA targets within the represented architecture space and inference stack. In wall-clock terms, at 5--20 minutes per properly measured architecture, direct profiling of one search's candidates would require ${\approx}44$--178 target-GPU-days, versus under 30 minutes for the offline surrogate-based search.

\section{Search vs.\ Search-Space Contribution} \label{sec:appendix_space_vs_search}
To separate the contribution of the search from the quality of the search space itself, we compare the Pareto front of the raw LHS sampling pool (1{,}000 architectures with measured RTX 5090 energy—the space alone, with no search) against the searched final candidates. The search dominates at every matched energy budget despite the pool containing $31\times$ more points: the best proxy score at budgets of $\leq 5 / 7.5 / 10 / 20$\,mJ improves by $+1.4 / +1.6 / +1.7 / +2.6$ (in Zen-score units; pool standard deviation 4.4), and the search concentrates 16\% of its candidates below 5\,mJ where only 0.5\% of LHS samples fall. The reported gains are therefore attributable to the search and predictors, not to the search space alone.

\section{Baseline Comparability Scope} \label{sec:appendix_baselines}
Figure~\ref{fig:profiling_sota} evaluates publicly released pretrained checkpoints, which reflect per-model training pipelines: distillation-based SSLD pretraining for HGNet-V2, and substantially larger, per-variant-tuned schedules for MobileNetV4. Figure~\ref{fig:final_results} instead compares architectural quality under one identical 300-epoch recipe at $224\times224$. The two views are not numerically interchangeable; recipe effects alone can move a fixed architecture by more than the gaps in question (e.g., ResNet-50 from 75.3\% to 80.4\%;~\citealp{wightman2021rsb}).

\begin{table}[h]
\centering
\small
\caption{Published ImageNet-1k-only MobileNetV4 training configurations vs.\ the unified recipe used in Figure~\ref{fig:final_results}.}
\label{tab:baseline-recipes}
\begin{tabular}{lll}
\toprule
Training setting & MNv4 published (Conv-S / Conv-M) & Unified recipe (all models) \\
\midrule
Epochs & 9{,}600 / 500 & 300 \\
Input resolution & 224 / 256 & 224, fixed for all models \\
Batch size & 4{,}096 / 4{,}096--16{,}384 & 1{,}024 \\
Peak learning rate & tuned per variant: 0.002 / 0.004 & $10^{-3}$, identical \\
Weight decay & tuned per variant: 0.01 / 0.1 & 0.05, identical \\
Dropout & tuned per variant: 0.3 / 0.2 & identical for all \\
Stochastic depth & tuned per variant: 0--0.075 & 0.1, identical \\
RandAugment magnitude & tuned per variant: 9 / 15 & identical for all \\
\bottomrule
\end{tabular}
\end{table}

Such training investments are architecture-agnostic: applied to MOSA architectures, they would shift all operating points upward together, so published-checkpoint deltas measure training compute and per-model tuning rather than architectural merit—the quantity Figure~\ref{fig:final_results} isolates.

\end{document}